\documentclass[11pt,a4paper]{article}
\usepackage[hmargin=29mm,top=27mm,bottom=29mm,footskip=13mm]{geometry}
\usepackage{amsmath,amssymb,amsthm,mathtools}
\usepackage{microtype}
\usepackage{enumitem}
\usepackage[numbers,sort&compress]{natbib}
\usepackage{xcolor}
\usepackage{xurl}
\usepackage{hyperref}
\definecolor{linkblue}{RGB}{24,65,110}
\hypersetup{
  colorlinks=true,allcolors=linkblue,
  pdftitle={List decoding Reed--Solomon codes from k+1 surviving symbols},
  pdfauthor={Yuting Li},
  pdfkeywords={Reed-Solomon codes, deletion errors, list decoding, polynomial interpolation, triangular rank}
}
\newcommand{\doi}[1]{\mbox{\href{https://doi.org/#1}{doi:\nolinkurl{#1}}}}
\newcommand{\natexlab}[1]{}
\setlist[enumerate]{leftmargin=2em,topsep=4pt,itemsep=2pt,parsep=0pt}
\theoremstyle{plain}
\newtheorem{theorem}{Theorem}[section]
\newtheorem{proposition}[theorem]{Proposition}
\newtheorem{lemma}[theorem]{Lemma}
\newtheorem{corollary}[theorem]{Corollary}
\theoremstyle{definition}
\newtheorem{definition}[theorem]{Definition}

\newcommand{\F}{\mathbb{F}}
\DeclareMathOperator{\RS}{RS}
\DeclareMathOperator{\Span}{span}
\newcommand{\one}{\mathbf{1}}
\newcommand{\e}{\mathbf{e}}
\newcommand{\cA}{\mathcal{A}}
\newcommand{\cL}{\mathcal{L}}

\title{\bfseries\boldmath List decoding Reed--Solomon codes\\[2pt]
  from \texorpdfstring{$k+1$}{k+1} surviving symbols}
\author{Yuting Li\\[2pt]
  \small\href{mailto:liyutingisme@gmail.com}{\texttt{liyutingisme@gmail.com}}}
\date{}

\begin{document}
\maketitle
\vspace{-1.5em}
\begin{abstract}
\noindent We study list decoding of Reed--Solomon codes under deletions for fixed dimension $k\geq 2$.
When exactly $k$ symbols survive, every $[n,k]$ Reed--Solomon code has worst-case list size $\Theta_k(n^k)$.
We show that one additional symbol suffices for a constant list size.
For each $n\geq k+1$, there exists an $[n,k]$ Reed--Solomon code over a prime field of size $O_k(n^{k(k+1)})$ for which every word of length $k+1$ has at most $\binom{2k-1}{k+1}$ candidate codewords.
\end{abstract}

\begin{quote}
\end{quote}

\section{Introduction}\label{sec:intro}

Let $k\geq 2$ be fixed.
A polynomial of degree less than $k$ is determined by its values at $k$ known, distinct points.
This elementary fact gives Reed--Solomon codes their erasure-correction property~\cite{RS}.
After deletions, the surviving symbols retain their order, but their original positions are unknown.
For every $[n,k]$ Reed--Solomon code, the word $(0^{k-1},1)$ has $\Theta_k(n^k)$ candidate codewords (Proposition~\ref{prop:threshold}).

How many symbols must survive to bound the list size independently of $n$?
One extra symbol suffices. There exist evaluation points for which every word of length $k+1$ has list size at most
\begin{equation}\label{eq:Lk}
 L_k=\binom{2k-1}{k+1}.
\end{equation}
The threshold $k+1$ is exact, although the bound in~\eqref{eq:Lk} need not be optimal.

\subsection{Related work}
Deletion correction has been studied since the work of Levenshtein~\cite{Levenshtein}.
Haeupler and Shahrasbi~\cite{HSsurvey} surveyed more recent developments.
Cheng, Guruswami, Haeupler, and Li~\cite{CGHL} established the half-Singleton bound for unique decoding of linear codes.
For an $[n,k]$ linear code with $n\geq 2k-1$, at least $2k-1$ symbols must survive to guarantee unique decoding under adversarial deletions.
Con, Shpilka, and Tamo~\cite{CST2022} constructed positive-rate linear codes over constant-size alphabets that efficiently correct any fixed fraction of insertions and deletions below $1/4$.
They also gave binary linear codes with an efficient decoder for any deletion fraction below $1/54$.
Cheng, Jin, Li, Wei, and Zheng~\cite{CJLWZ2023} subsequently constructed linear insertion/deletion codes in the high-rate and high-noise regimes.

Tonien and Safavi-Naini~\cite{TSN} constructed deletion-correcting codes using generalized Reed--Solomon codes and their subcodes.
For ordinary Reed--Solomon codes, Con, Shpilka, and Tamo~\cite{CST,CSTcorrection} showed that suitably chosen evaluation points suffice for unique decoding from $2k-1$ surviving symbols.
In dimension two, they later showed that the optimal alphabet size is $q=\Theta(n^3)$~\cite{CSTtwo}.
Banerjee, Con, Wachter-Zeh, and Yaakobi~\cite{BCWY} reduced list decoding from insertions and deletions to list recovery and used this reduction to obtain an efficient unique-decoding algorithm for Reed--Solomon codes in a restricted error regime.
Con, Guo, Li, and Zhang~\cite{CGLZ} proved that random Reed--Solomon codes approach the half-Singleton bound over alphabets of size linear in $n$.

Liu, Tjuawinata, and Xing~\cite[Theorem~VI.1]{LTX} derived a list-decoding guarantee for certain Reed--Solomon codes from their minimum insertion/deletion distance.
Their condition $\tau_D<1-2k/n$ on the deletion fraction requires more than $2k$ surviving symbols even in the deletion-only case.
Li, Gabrys, and Farnoud~\cite{LGF} constructed binary linear codes that are list decodable from edits.
Their rates approach one as the edit fraction tends to zero, and the list size may grow with $n$.
The generalized half-Singleton bound of Verma, Hollanti, and Tajeddine~\cite[Corollary~8]{VHT} gives a necessary condition for a prescribed list size.
In our notation, if an $[n,k]$ linear code over $\F_q$ with $q\geq 3$ is list decodable from $m$ surviving symbols with list size $L$, where $k\leq m<n$, then $m\geq k-1+\lceil k/L\rceil$.

\subsection{Proof idea}
We first work over $K=F(X_1,\ldots,X_n)$, taking the evaluation points to be indeterminates over a finite field $F$.
A constant word of length $k+1$ has a unique candidate.
For nonconstant $y\in K^{k+1}$, we count the possible choices of surviving positions, called compatible embeddings.

An embedding $I$ is compatible with $y$ precisely when $H_I\cdot y=0$ for a certain vector $H_I$.
Since the all-ones vector $\one$ satisfies every such equation, the vectors for compatible embeddings lie in $\Span_K\{\one,y\}^{\perp}$, a space of dimension $k-1$.
More than $L_k$ compatible embeddings would contain a growing sequence of length $k$, each embedding introducing a new position (Definition~\ref{def:growing}).
We show that the corresponding $k$ vectors are linearly independent, a contradiction.
Finally, we specialize the evaluation points to a finite field while preserving this independence.

\section{Model and main results}\label{sec:model}

Let $[n]=\{1,\ldots,n\}$. For a field $F$ and a sequence $\alpha=(\alpha_1,\ldots,\alpha_n)$ of distinct elements of $F$, define
\[
 \RS_k(\alpha)=\{(f(\alpha_1),\ldots,f(\alpha_n)):f\in F[T],\ \deg f<k\}.
\]
Throughout, $n\geq k$, so distinct message polynomials give distinct codewords.
For $1\leq m\leq n$, we call a tuple $I=(i_1,\ldots,i_m)$ with $1\leq i_1<\cdots<i_m\leq n$ an \emph{embedding}.
We identify $I$ with the set $\{i_1,\ldots,i_m\}$, ordered as in $[n]$.

For $y=(y_1,\ldots,y_m)\in F^m$, let
\begin{align}
 \cL(y)&=\{f\in F[T]:\deg f<k,\ f(\alpha_{i_j})=y_j\ (j\in[m])
                   \text{ for some }I\},\label{eq:candidates}\\
 \cA(y)&=\{I:\text{ there is an }f\in F[T],\ \deg f<k,
                   \text{ with }f(\alpha_{i_j})=y_j\ (j\in[m])\}.
                   \label{eq:embeddings}
\end{align}
Thus $\cL(y)$ is the list of possible messages, and $\cA(y)$ is the set of compatible embeddings.
When $m\geq k$, interpolation assigns a unique polynomial to each compatible embedding.
Every candidate arises this way, so
\begin{equation}\label{eq:surjection}
 |\cL(y)|\leq |\cA(y)|.
\end{equation}
A candidate for a word is also a candidate for each of its prefixes.
Thus a list bound at received length $m$ applies whenever at least $m$ symbols survive.

\begin{theorem}\label{thm:main}
Let $k\geq 2$ and $n\geq k+1$, and set
\begin{equation}\label{eq:Dnk}
 D_{n,k}=\binom n2+k\binom k2\binom n{k+1}^{\!k},
 \qquad L_k=\binom{2k-1}{k+1}.
\end{equation}
For every finite field $F$ with $|F|>D_{n,k}$, there exist $n$ distinct evaluation points in $F$ such that
\begin{enumerate}
\item $|\cA(y)|\leq L_k$ for every nonconstant $y\in F^{k+1}$.
\item $|\cL(y)|\leq L_k$ for every $y\in F^{k+1}$.
\end{enumerate}
In particular, for fixed $k$, such evaluation points exist over a prime field of size $O_k(n^{k(k+1)})$.
\end{theorem}

The distinction between the two bounds matters for constant words.
If $y=c\one$ has length $k+1$, every embedding is compatible with the polynomial $f=c$.
Conversely, for any candidate $f$, the polynomial $f-c$ vanishes at $k+1$ distinct points, so
\begin{equation}\label{eq:constant}
 \cL(c\one)=\{c\},\qquad
 |\cA(c\one)|=\binom n{k+1}.
\end{equation}

When exactly $k$ symbols survive, every embedding gives a polynomial by interpolation.
For the word $(0^{k-1},1)$, at most $k-1$ embeddings yield the same polynomial.

\begin{proposition}\label{prop:threshold}
For every field $F$, every $n\geq k\geq2$, and every sequence of $n$ distinct evaluation points,
\begin{equation}\label{eq:k-lower}
 \left|\cL(0^{k-1},1)\right|
 \geq \left\lceil\frac{1}{k-1}\binom nk\right\rceil.
\end{equation}
For every $z\in F^k$, one also has $|\cL(z)|\leq\binom nk$.
\end{proposition}

\begin{proof}
For each embedding $I=(i_1<\cdots<i_k)$ of $(0^{k-1},1)$, interpolation gives
\[
 f_I(T)=\frac{\prod_{a=1}^{k-1}(T-\alpha_{i_a})}
                    {\prod_{a=1}^{k-1}(\alpha_{i_k}-\alpha_{i_a})}.
\]
If several embeddings give the same polynomial $f$, their first $k-1$ evaluation points form the full set of roots of $f$, so the first $k-1$ indices are fixed.
The final evaluation point is a root of $f-1$.
Since $f-1$ has degree $k-1$, at most $k-1$ embeddings give the same $f$.
Counting the $\binom nk$ embeddings proves~\eqref{eq:k-lower}.
For arbitrary $z$, every embedding determines one interpolating polynomial, giving the upper bound.
\end{proof}

More generally, every nonconstant $z\in F^k$ has $\Theta_k(n^k)$ candidates.
Indeed, each candidate $f$ is nonconstant, so for each $j$ at most $k-1$ indices $i$ satisfy $f(\alpha_i)=z_j$.
Thus at most $(k-1)^k$ of the $\binom nk$ embeddings yield the same $f$. For constant $z$, interpolation gives only the corresponding constant polynomial.

\begin{corollary}\label{cor:threshold}
For fixed $k\geq 2$, the worst-case list size at received length $k$ is $\Theta_k(n^k)$ for every $[n,k]$ Reed--Solomon code.
Allowing the field to grow with $n$, the smallest received length admitting a list bound independent of $n$ is $k+1$.
\end{corollary}

\begin{proof}
Combine Theorem~\ref{thm:main} and Proposition~\ref{prop:threshold}.
For lengths below $k$, every prefix of $(0^{k-1},1)$ retains all the candidates counted in~\eqref{eq:k-lower}.
\end{proof}

\section{Code construction over a rational function field}\label{sec:K}
For the rest of the paper, let $k\geq 2$ and $n\geq k+1$.
Let $F$ be a finite field and $K=F(X_1,\ldots,X_n)$, where $X_1,\ldots,X_n$ are algebraically independent over $F$.
We first consider the Reed--Solomon code
\[
 \mathcal{C}=\{(f(X_1),\ldots,f(X_n)):f\in K[T],\ \deg f<k\}.
\]
We show that $\mathcal{C}$ is list decodable from $k+1$ surviving symbols with list size at most $L_k$.

A generator matrix of $\mathcal{C}$ is
\[
G=
\begin{pmatrix*}[c]
1 & 1 & 1 & \cdots & 1\\
X_1 & X_2 & X_3 & \cdots & X_n\\
X_1^2 & X_2^2 & X_3^2 & \cdots & X_n^2\\
\vdots & \vdots & \vdots & \ddots & \vdots\\
X_1^{k-1} & X_2^{k-1} & X_3^{k-1} & \cdots & X_n^{k-1}
\end{pmatrix*}.
\]
For an embedding $I$ of length $k+1$, let $G_I$ be the $k\times(k+1)$ submatrix of $G$ consisting of the columns indexed by $I$.
Write $\operatorname{row}(G_I)$ for its row space.
For $y\in K^{k+1}$, we have $I\in\cA(y)$ if and only if $y\in\operatorname{row}(G_I)$.

Let $G_{I,j}$ be the matrix obtained by deleting the $j$th column of $G_I$.
Define the column vector $H_I\in K^{k+1}$ by
\[
 (H_I)_j=(-1)^j\det G_{I,j}\qquad (j\in[k+1]).
\]
Each entry is a signed Vandermonde determinant of degree $\binom{k}{2}$.
In particular, $G_I$ has rank $k$ and $H_I\neq 0$.
Cofactor expansion gives $G_IH_I=0$, so $H_I$ spans the one-dimensional kernel of $G_I$.
Hence
\[
 I\in\cA(y)\iff y\in\operatorname{row}(G_I)\iff H_I\cdot y=0.
\]
Since the first row of $G_I$ is $\one$, we also have $H_I\cdot\one=0$.
For nonconstant $y$, the vectors $H_I$ with $I\in\cA(y)$ therefore lie in the $(k-1)$-dimensional space $\Span_K\{\one,y\}^{\perp}$.
The next two lemmas relate the number of compatible embeddings to the dimension of this space.

\begin{definition}\label{def:growing}
A sequence of nonempty sets $A_1,\ldots,A_t$ is
\emph{growing} if
\[
A_j \setminus \bigcup_{a<j} A_a \neq \varnothing
\qquad (2\le j\le t).
\]
For a finite family $\mathcal{B}$, let $g(\mathcal{B})$
be the maximum length of such a sequence of its members,
with $g(\varnothing)=0$.
\end{definition}

The parameter $g(\mathcal{B})$ is the triangular rank of $\mathcal{B}$~\cite{NR}.

\begin{lemma}\label{lem:growing}
Let $s,r\ge 1$. If $\mathcal{B}$ is a finite family of
$s$-element sets with $g(\mathcal{B})\le r$, then
\begin{equation}
|\mathcal{B}|\le \binom{s+r-1}{s}.
\label{eq:growing-bound}
\end{equation}
\end{lemma}

\begin{proof}
We argue by induction on $s+r$.
For $s=1$, any ordering of the family is growing, so $|\mathcal{B}|\leq r$.
For $r=1$, the family contains at most one set, so $|\mathcal{B}|\leq 1$.

Suppose $s,r\ge 2$ and $\mathcal{B}$ is nonempty.
Fix an element $a$ of one of its sets, and put
\[
\mathcal{B}_0
=\{B\in\mathcal{B}:a\notin B\},
\qquad
\mathcal{B}_1
=\{B\setminus\{a\}:B\in\mathcal{B},\ a\in B\}.
\]

To any growing sequence in $\mathcal{B}_0$ we can
append a set containing $a$, so
$g(\mathcal{B}_0)\le r-1$.
Adding $a$ back to each set in a growing sequence
in $\mathcal{B}_1$ gives one of the same length
in $\mathcal{B}$, so $g(\mathcal{B}_1)\le r$.
Induction and Pascal's identity give
\[
|\mathcal{B}|
=|\mathcal{B}_0|+|\mathcal{B}_1|
\le \binom{s+r-2}{s}
+\binom{s+r-2}{s-1}
=\binom{s+r-1}{s}.
\]
\end{proof}

\begin{lemma}\label{lem:independent}
If $I_1,\ldots,I_t$ is a growing sequence of
$(k+1)$-element embeddings and $t\le k$,
then $H_{I_1},\ldots,H_{I_t}$ are linearly
independent over $K$.
\end{lemma}
\begin{proof}
We argue by induction on $t$. For $t=1$, the vector $H_{I_1}$ is nonzero.

Suppose $2\leq t\leq k$ and the first $t-1$ vectors are linearly independent over $K$.
Choose $v\in I_t\setminus\bigcup_{a<t}I_a$ and let $E=F(X_i:i\neq v)$, so $K=E(X_v)$.
The first $t-1$ vectors have entries in $E$, and their span $U$ over $E$ has dimension $t-1$.
Only the last column of
\[
 M_t(X_v)=\bigl[\,H_{I_1}\ \cdots\ H_{I_{t-1}}\ H_{I_t}(X_v)\,\bigr]
\]
depends on $X_v$.

Write $I_t=(i_1,\ldots,i_{k+1})$ and $v=i_b$.
For $j\neq b$, setting $X_v=X_{i_j}$ makes columns $b$ and $j$ of $G_{I_t}$ equal.
Every cofactor except those in positions $b$ and $j$ then vanishes.
The $b$th cofactor is a nonzero Vandermonde determinant up to sign, and the entries of $H_{I_t}$ sum to zero.
Thus
\[
 H_{I_t}(X_{i_j})=c(\e_b-\e_j)\qquad (j\neq b),
\]
where $c=(H_{I_t})_b\in E\setminus\{0\}$ and $\e_j$ is the $j$th coordinate vector.
These $k$ vectors are linearly independent, whereas $\dim_E U=t-1<k$.
For some $j\neq b$, the specialized last column therefore lies outside $U$.
At this specialization, $M_t(X_{i_j})$ has a nonzero $t\times t$ minor.
The corresponding minor of $M_t(X_v)$ is a nonzero polynomial in $E[X_v]$, proving independence over $K$.
\end{proof}

\begin{lemma}\label{lem:codesK}
For the code $\mathcal{C}$ over $K$ defined above, the following bounds hold.
\begin{enumerate}
\item $|\cA(y)|\leq L_k$ for every nonconstant $y\in K^{k+1}$.
\item $|\cL(y)|\leq L_k$ for every $y\in K^{k+1}$.
\end{enumerate}
\end{lemma}

\begin{proof}
For constant $y$, we have $|\cL(y)|=1$ by~\eqref{eq:constant}.
Suppose $y$ is nonconstant and $|\cA(y)|>L_k$.
By Lemma~\ref{lem:growing} with $s=k+1$ and $r=k-1$, the family $\cA(y)$ contains a growing sequence $I_1,\ldots,I_k$.
By Lemma~\ref{lem:independent}, the corresponding vectors $H_{I_1},\ldots,H_{I_k}$ are linearly independent over $K$.
This is impossible because they all lie in $\Span_K\{\one,y\}^{\perp}$, which has dimension $k-1$.
Hence $|\cA(y)|\leq L_k$, and~\eqref{eq:surjection} gives the list bound.
\end{proof}

\section{Specialization to finite fields}\label{sec:finite}

Let $\pi:K^{k+1}\to K^k$ be the projection that drops the last coordinate.
On $\one^\perp$ this map is an isomorphism, since the last coordinate is the negative of the sum of the others.
Thus $\pi$ preserves linear independence among the vectors $H_I$.

Let $\mathcal{S}$ be the family of ordered growing sequences $S=(I_1,\ldots,I_k)$ of $(k+1)$-element subsets of $[n]$.
For each $S\in\mathcal{S}$, define
\[
 p_S(X_1,\ldots,X_n)=
 \det\bigl[\,\pi(H_{I_1})\ \cdots\ \pi(H_{I_k})\,\bigr].
\]
By Lemma~\ref{lem:independent}, $p_S\neq 0$, and the entry degrees give $\deg p_S\leq k\binom{k}{2}$.
Since $|\mathcal{S}|\leq\binom{n}{k+1}^k$, the following nonzero polynomial has total degree at most $D_{n,k}$ from~\eqref{eq:Dnk}.
\[
 Q(X_1,\ldots,X_n)=
 \prod_{1\leq i<j\leq n}(X_i-X_j)
 \prod_{S\in\mathcal{S}}p_S(X_1,\ldots,X_n).
\]

\begin{proof}[Proof of Theorem~\ref{thm:main}]
Since $|F|>D_{n,k}$, the Schwartz--Zippel lemma~\cite{Schwartz,Zippel} guarantees a choice of $\alpha=(\alpha_1,\ldots,\alpha_n)\in F^n$ with $Q(\alpha)\neq 0$.
The points $\alpha_i$ are distinct, and $p_S(\alpha)\neq 0$ for every $S\in\mathcal{S}$.
The Reed--Solomon code $\mathcal{C}=\RS_k(\alpha)$ has generator matrix
\[
G=
\begin{pmatrix*}[c]
1 & 1 & 1 & \cdots & 1\\
\alpha_1 & \alpha_2 & \alpha_3 & \cdots & \alpha_n\\
\alpha_1^2 & \alpha_2^2 & \alpha_3^2 & \cdots & \alpha_n^2\\
\vdots & \vdots & \vdots & \ddots & \vdots\\
\alpha_1^{k-1} & \alpha_2^{k-1} & \alpha_3^{k-1} & \cdots & \alpha_n^{k-1}
\end{pmatrix*}.
\]
Define $G_I$ and $H_I$ as in Section~\ref{sec:K}, now over $F$.
For $y\in F^{k+1}$ we again have
\[
 I\in\cA(y)\iff y\in\operatorname{row}(G_I)\iff H_I\cdot y=0.
\]
If $y$ is constant, then $|\cL(y)|=1$ by~\eqref{eq:constant}.
Otherwise, all $H_I$ with $I\in\cA(y)$ lie in the $(k-1)$-dimensional space $\Span_F\{\one,y\}^{\perp}$.
A growing sequence $S=(I_1,\ldots,I_k)$ in $\cA(y)$ would give $k$ independent vectors in this space because $p_S(\alpha)\neq 0$.
Thus $g(\cA(y))\leq k-1$.
By~\eqref{eq:surjection} and Lemma~\ref{lem:growing} with $s=k+1$ and $r=k-1$,
\[
 |\cL(y)|\leq |\cA(y)|\leq\binom{2k-1}{k+1}=L_k.
\]

By Bertrand's postulate, there is a prime $q$ with $D_{n,k}<q<2D_{n,k}$.
Since $D_{n,k}=O_k(n^{k(k+1)})$ by~\eqref{eq:Dnk}, the result follows by taking $F=\F_q$.
\end{proof}

\begin{samepage}
\section{Conclusion}\label{sec:questions}
For fixed $k\geq 2$, the worst-case list size for every $[n,k]$ Reed--Solomon code is $\Theta_k(n^k)$ when $k$ symbols survive.
With $k+1$ surviving symbols, there exist $[n,k]$ Reed--Solomon codes over prime fields of size $O_k(n^{k(k+1)})$ with list size at most $\binom{2k-1}{k+1}$.
\par
\end{samepage}

\section*{Acknowledgment of AI assistance}
ChatGPT-6.3 Astra was used during the development of this work to assist with mathematical
exploration. The authors take full responsibility for the correctness, originality, and integrity of the
work.

\begingroup
\interlinepenalty=10000
\bibliographystyle{unsrtnat}
\bibliography{references}
\endgroup

\end{document}